\documentclass[aps,prb,twocolumn,superscriptaddress,floatfix]{revtex4-2}
\usepackage{graphicx,amsmath,bm}
\newcommand{\kk}{{\bm k}}
\begin{document}

\title{From band spectra to spectral densities: an elementary introduction to
the modern picture of electrons in solids, with a simple model of
metallic hydrogen}

\author{Michael V. Sadovskii}

\affiliation{Institute for Electrophysics, RAS Ural Branch, Amundsen str.~106,
Ekaterinburg 620016, Russia}

\begin{abstract}

Textbook band theory, and the Kohn--Sham band structures of density functional
theory, describe electrons in a crystal by dispersion curves: at each
quasimomentum there is a set of sharp energy levels. Interacting electrons
require a wider language, in which the basic object is the spectral density
$A(\kk,\omega)$, and the notions of damping, quasiparticle residue, incoherent
states and spectral maps appear. This is also the language of angle-resolved
photoemission spectroscopy (ARPES). We introduce it step by step in a pedagogic
manner for a broad
physics audience. The main illustration is a minimal model of atomic metallic
hydrogen: electrons in the screened potential of protons on a lattice,
supplemented by a local Hubbard repulsion $U$ and treated within dynamical
mean-field theory (DMFT). As $U$ grows, the familiar band turns into a narrowing
quasiparticle band and two Hubbard bands, and finally the metal becomes an
insulator. The model is used as a theoretical laboratory;
it is not a prediction for real hydrogen.

\end{abstract}

\maketitle

\section{Introduction: two pictures of the same electrons}

Every physicist learns that electrons in a crystal form energy bands
\cite{AshcroftMermin}. One draws curves $\epsilon_n(\kk)$, fills them
with electrons up to the Fermi energy $E_F$, and decides whether the crystal
is a metal or an insulator. This picture is among the great successes of
quantum theory. Modern electronic structure calculations based on density
functional theory (DFT) \cite{Hohenberg64,Kohn65,Jones15} have made it
quantitative for an enormous number of materials.

A modern photoemission experiment, however, does not show thin curves.
It shows a two-dimensional intensity map in the plane of momentum and energy,
with some features sharp, others broad, and some spread over electron volts
\cite{Damascelli03,Sobota21}. Parts of this width are due to the instrument and
the surface, but an essential part is intrinsic: an electron removed from an
interacting system does not leave behind a single stationary state.

The theory able to describe this was developed within the many-body physics of
Green's functions \cite{AGD,SadDiag}, starting from Landau's idea of
quasiparticles \cite{Landau57}. For strongly correlated electrons a particularly
transparent and practical approach is DMFT
\cite{Metzner89,Georges92,Georges96,KotliarVollhardt04}, now routinely combined
with DFT \cite{Kotliar06}. Our aim is to show how these ideas extend, rather
than replace, the textbook picture. The reader is assumed to know quantum
mechanics and elementary solid state physics.

\section{The model}

We need a system that is as simple as possible and still has a real crystal
band structure. Atomic metallic hydrogen, predicted by Wigner and Huntington
\cite{Wigner35}, offers an idealization of this kind: one proton and one
electron per cell, no inner shells, no $d$ or $f$ states. We place the protons
on an fcc, bcc or sc lattice and let each electron move in the potential of all
protons, screened by the other electrons \cite{SadJL},
\begin{equation}
V(\bm r)=\sum_{\bm G\neq0}V_{\bm G}e^{i\bm G\cdot\bm r},\qquad
V_{\bm G}=-\frac{4\pi}{\Omega G^2\varepsilon(G)},\label{V}
\end{equation}
(atomic units), where $\bm G$ are reciprocal lattice vectors,
$\Omega=4\pi r_s^3/3$ is the cell volume, and $\varepsilon(G)$ is the static
Lindhard dielectric function. All results below refer to $r_s=1$ (where $r_s$
is an average interelectron distance in units of Bohr radius).

We stress what this model is not. Real dense hydrogen has nonlinear screening,
moving protons, and a complicated sequence of structures. We use the model only
because every step can be followed explicitly.

\section{The textbook picture: band theory}

\subsection{Bloch states and dispersion curves}

\begin{figure}
\includegraphics[width=\columnwidth]{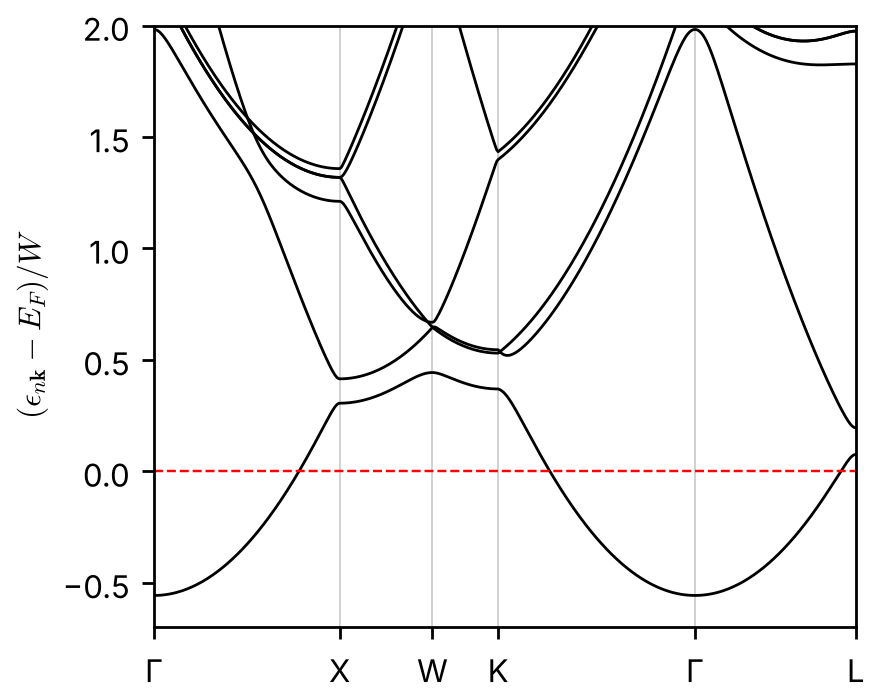}
\caption{Textbook band structure of the model (fcc, eight lowest bands).
The dashed line is the Fermi level.}\label{bands}
\end{figure}

In a periodic potential the one-electron states are Bloch waves. Expanding them
in plane waves,
\begin{equation}
\psi_{n\kk}(\bm r)=\sum_{\bm G}c_{n\kk}(\bm G)\,e^{i(\kk+\bm G)\cdot\bm r},
\end{equation}
turns the Schr\"odinger equation into a matrix eigenvalue problem,
\begin{equation}
\frac{(\kk+\bm G)^2}{2}c_{n\kk}(\bm G)+\sum_{\bm G'}
V_{\bm G-\bm G'}c_{n\kk}(\bm G')=\epsilon_{n\kk}c_{n\kk}(\bm G).
\end{equation}
Its eigenvalues are the bands (Fig.~\ref{bands}) \cite{SadJL}. The potential is
weak compared with the kinetic energy, so the bands are close to free-electron
parabolas folded into the Brillouin zone, with gaps at zone boundaries.
The lowest band has a width $W\approx89$~eV for fcc, which we use as the energy
unit. With one electron per cell it is essentially half filled: the model is
a metal.

\subsection{What DFT adds, and what it keeps}

In real materials the potential felt by an electron depends on the distribution
of all the others. The Hohenberg--Kohn theorem \cite{Hohenberg64} states that
the ground-state energy is a functional of the density, and the Kohn--Sham
construction \cite{Kohn65} reduces its calculation to a self-consistent
one-electron problem with an effective potential. Our Eq.~(\ref{V}) is a crude,
non-self-consistent analogue of such a potential.

The Kohn--Sham eigenvalues are very often compared with experiment as if they
were electron energies, frequently with great success. Strictly speaking,
they are auxiliary quantities of a ground-state theory, not the energies for
adding or removing electrons. In particular, they are real numbers: every state
lives forever. There is no place in this construction for damping, or for the
transfer of spectral weight from a band into other energies.

\section{The many-body language}

\subsection{Green's function and spectral density}

Ask a different question: if we add an electron with momentum $\kk$ to the
ground state (or remove one), with what probability does the energy change by
$\omega$? The answer is the spectral density $A(\kk,\omega)$, which is obtained
from the retarded Green's function,
\begin{equation}
A(\kk,\omega)=-\frac{1}{\pi}{\rm Im}\,G^R(\kk,\omega),\qquad
\int_{-\infty}^{\infty}d\omega\,A(\kk,\omega)=1.
\end{equation}
The sum rule says that for each $\kk$ (and band, spin) there is exactly one
electron state to distribute over energies. Without interactions all of it sits
at one point, $A=\delta(\omega-\epsilon_\kk+\mu)$: a dispersion curve is just a
spectral density with infinitely sharp peaks.

\subsection{Self-energy}

All the effects of the interaction can be collected in the self-energy $\Sigma$,
\begin{equation}
G(\kk,\omega)=\frac{1}{\omega+\mu-\epsilon_\kk-\Sigma(\kk,\omega)},
\end{equation}
where $\mu$ is the chemical potential. ${\rm Re}\,\Sigma$ shifts the energy
levels, while ${\rm Im}\,\Sigma^R\le0$ gives them a finite width.
Because $\Sigma$ depends on $\omega$, this equation may have several solutions
or broad structures: one band can produce several features.

\subsection{Quasiparticles: energy, damping, residue}

Suppose that near some energy the denominator has a root with small imaginary
part. Let $E_\kk$ solve $E_\kk=\epsilon_\kk-\mu+{\rm Re}\,\Sigma(\kk,E_\kk)$,
and expand $\Sigma$ to first order in $\omega-E_\kk$. Then
\begin{equation}
G(\kk,\omega)\simeq\frac{Z_\kk}{\omega-E_\kk+i\gamma_\kk}
+G_{\rm inc}(\kk,\omega),\label{qp}
\end{equation}
\begin{equation}
Z_\kk=\Big[1-\frac{\partial{\rm Re}\,\Sigma}{\partial\omega}
\Big]^{-1}_{E_\kk},\qquad\gamma_\kk=Z_\kk|{\rm Im}\,\Sigma(\kk,E_\kk)|.
\end{equation}
The first term is a quasiparticle: a Lorentzian of position $E_\kk$, half-width
$\gamma_\kk$ (lifetime $\hbar/2\gamma_\kk$) and weight $Z_\kk\le1$.
The remaining weight $1-Z_\kk$ is in the incoherent part, which has
no single energy.

In a normal Fermi liquid $|{\rm Im}\,\Sigma|\propto\omega^2+(\pi T)^2$ at
small $\omega$ and $T$ \cite{AGD}. The damping then vanishes faster than the
energy itself, and quasiparticles are well defined near the Fermi surface.
This is why band theory works so well for low-energy properties of many metals,
with renormalized parameters.

\subsection{Where the residue can be seen: the momentum distribution}

The mean occupation of the state $\kk$ is

\begin{equation}
n_\kk=\int_{-\infty}^{\infty}d\omega\,A(\kk,\omega)f(\omega),
\end{equation}
with $f$ the Fermi function. For free electrons at $T=0$, $n_\kk$ drops
from 1 to 0 at the Fermi surface. With interactions the drop survives but is
reduced to $Z$ \cite{Luttinger60}. The Luttinger theorem states in addition
that the volume enclosed by this surface is fixed by the number of electrons.

\section{Correlations}

\subsection{The Hubbard interaction}

The simplest interaction is a repulsion $U$ between two electrons on the same
site \cite{Hubbard63},
\begin{equation}
H=\sum_{\kk\sigma}\epsilon_\kk c^\dagger_{\kk\sigma}c_{\kk\sigma}
+U\sum_in_{i\uparrow}n_{i\downarrow},
\end{equation}
written here for the lowest band. In band theory a half-filled band is always
a metal. Consider the opposite limit of isolated sites, each with one electron.
Removing that electron and adding a second one differ in energy by $U$, and at
half filling
\begin{equation}
G(\omega)=\frac{1/2}{\omega-U/2}+\frac{1/2}{\omega+U/2}.\label{atom}
\end{equation}
One level has become two, each with weight 1/2. When hopping is restored, they
broaden into the lower and upper Hubbard bands. If $U$ is large enough, they do
not overlap, and the crystal is an insulator although band theory predicts a
metal. This is the Mott insulator \cite{Mott49}.

\subsection{The idea of DMFT}

The difficult problem is what happens between the two limits.
DMFT \cite{Georges96} makes one approximation: the self-energy does not depend
on momentum, $\Sigma(\kk,\omega)\to\Sigma(\omega)$. This becomes exact for a
lattice of infinite dimensionality \cite{Metzner89}. One site is then considered
as a quantum impurity exchanging electrons with a bath that represents the rest
of the crystal. The bath is found self-consistently:
\begin{enumerate}
\item Guess $\Sigma(\omega)$.
\item Compute the local Green's function of the lattice,
$G(\omega)=\sum_\kk[\omega+\mu-\epsilon_\kk-\Sigma(\omega)]^{-1}$.
\item Find the bath from ${\cal G}_0^{-1}=G^{-1}+\Sigma$.
\item Solve the impurity problem with this bath and obtain a new $\Sigma$.
\item Repeat until $\Sigma$ no longer changes.
\end{enumerate}
It is a mean-field theory, but unlike ordinary mean-field (Hartree--Fock)
theory the mean field is a function of frequency and keeps all local quantum
fluctuations in time. The band structure enters only in step 2, which is why
DMFT combines naturally with DFT \cite{Kotliar06}.

For step 4 we use iterated perturbation theory (IPT) adapted to an asymmetric
band \cite{Kajueter96}. It is an interpolation that is correct at weak coupling
and in the atomic limit, fast, and works directly at real frequencies, but it
is not exact.

\section{What happens to the bands}

\subsection{Spectral maps}

\begin{figure*}
\includegraphics[width=0.99\textwidth]{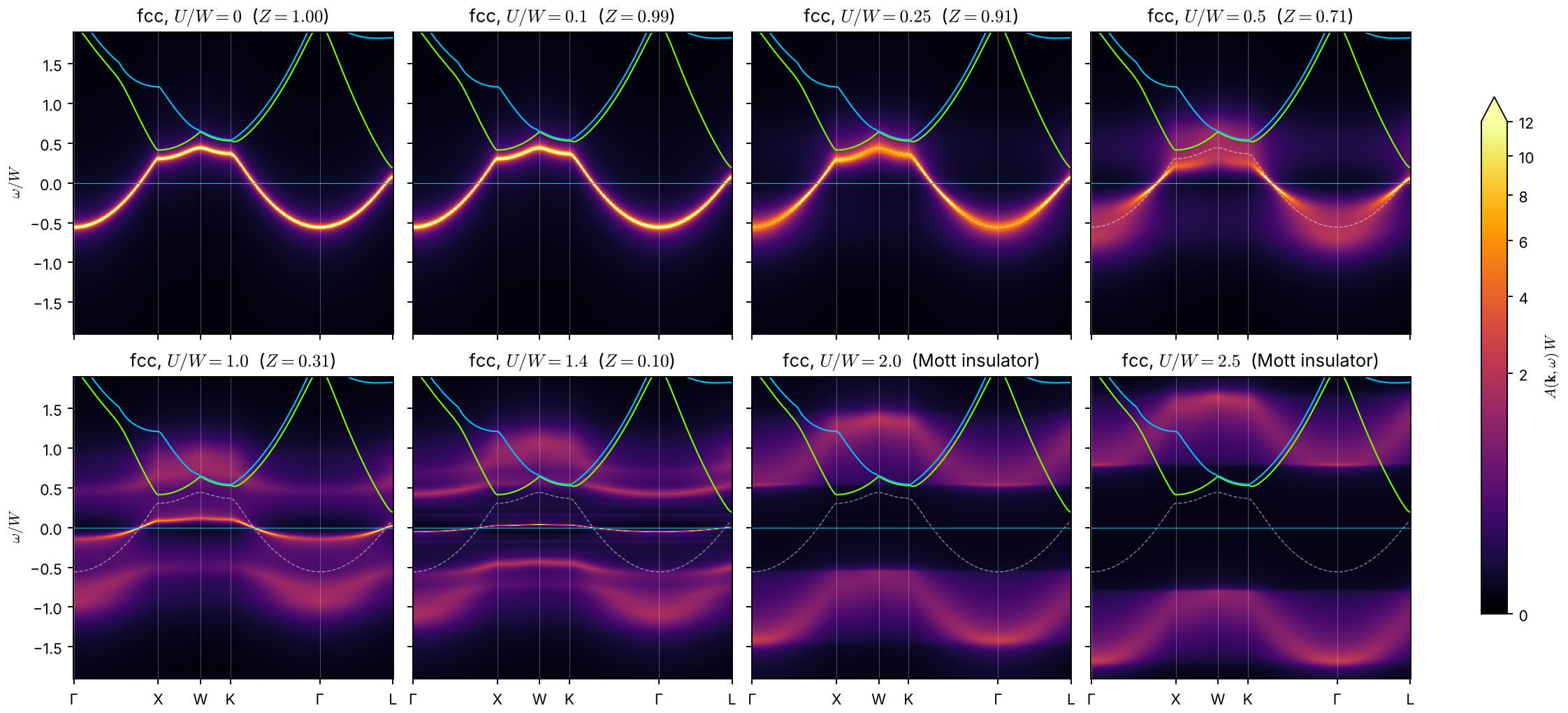}
\caption{Spectral maps of the one-band model (fcc). The dashed line is the
band-theory dispersion. Color shows $A(\kk,\omega)$ on a nonlinear scale;
a small artificial broadening is used to make sharp peaks visible.}
\label{map}
\end{figure*}

Figure~\ref{map} is the central picture of this article: $A(\kk,\omega)$ along
symmetry lines for growing $U$. It should be compared with the single thin curve
of band theory.

At $U=0$ we recover the textbook band. At $U/W=0.1$ almost nothing changes,
and at 0.25 the states far from $E_F$ begin to blur. At 0.5 the damping far
from $E_F$ is strong, while states near $E_F$ stay sharp, as Fermi-liquid theory
requires. At $U/W=1$ there are three structures: a flattened quasiparticle band
and two broad Hubbard bands that still follow the shape of the original
dispersion. At 1.4 the quasiparticle band is very narrow. At 2 and 2.5 it has
disappeared and there is a gap: a Mott insulator.

\subsection{Line shapes and self-energy}

\begin{figure*}
\includegraphics[width=0.92\textwidth]{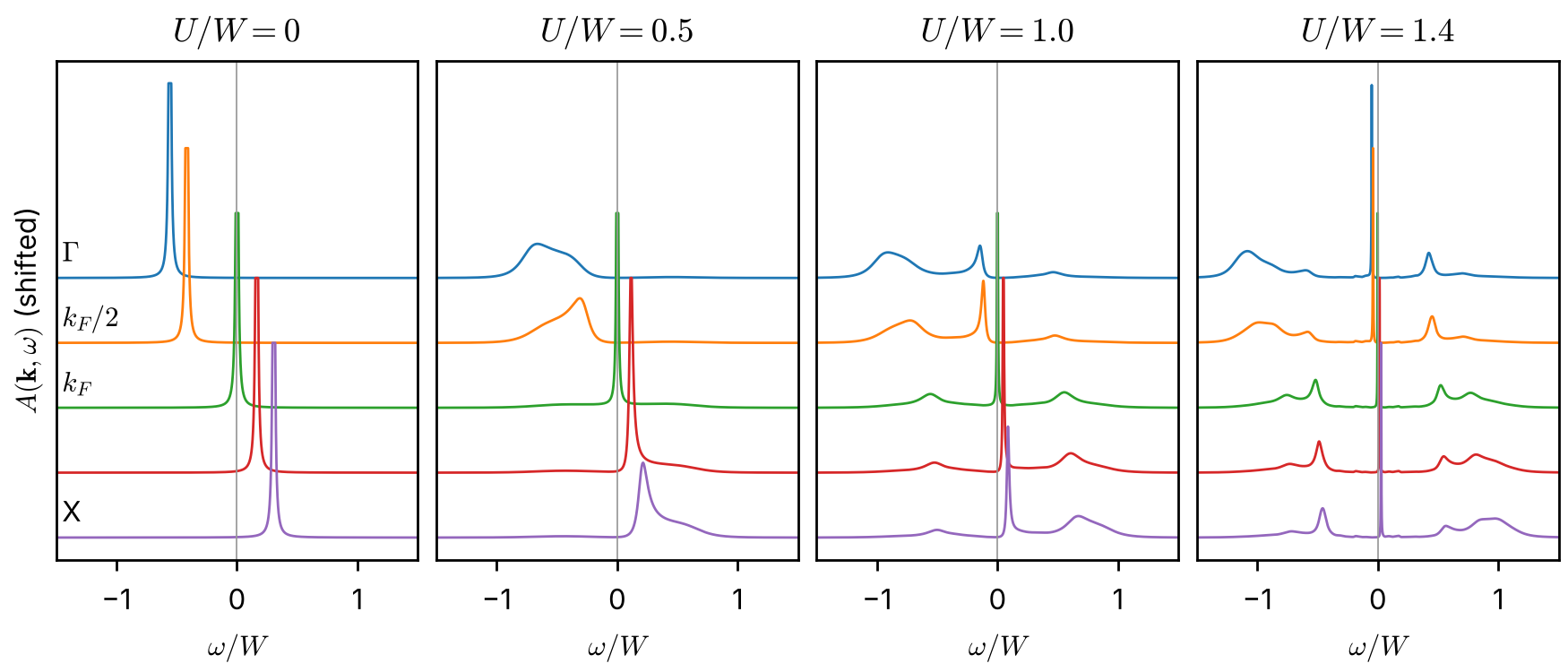}
\caption{$A(\kk,\omega)$ at several momenta on the line $\Gamma$--X
(from top: $\Gamma$, $k_F/2$, $k_F$, between $k_F$ and X, X). Curves are shifted
vertically; very high peaks are truncated.}
\label{edc}
\end{figure*}

\begin{figure}
\includegraphics[width=0.95\columnwidth]{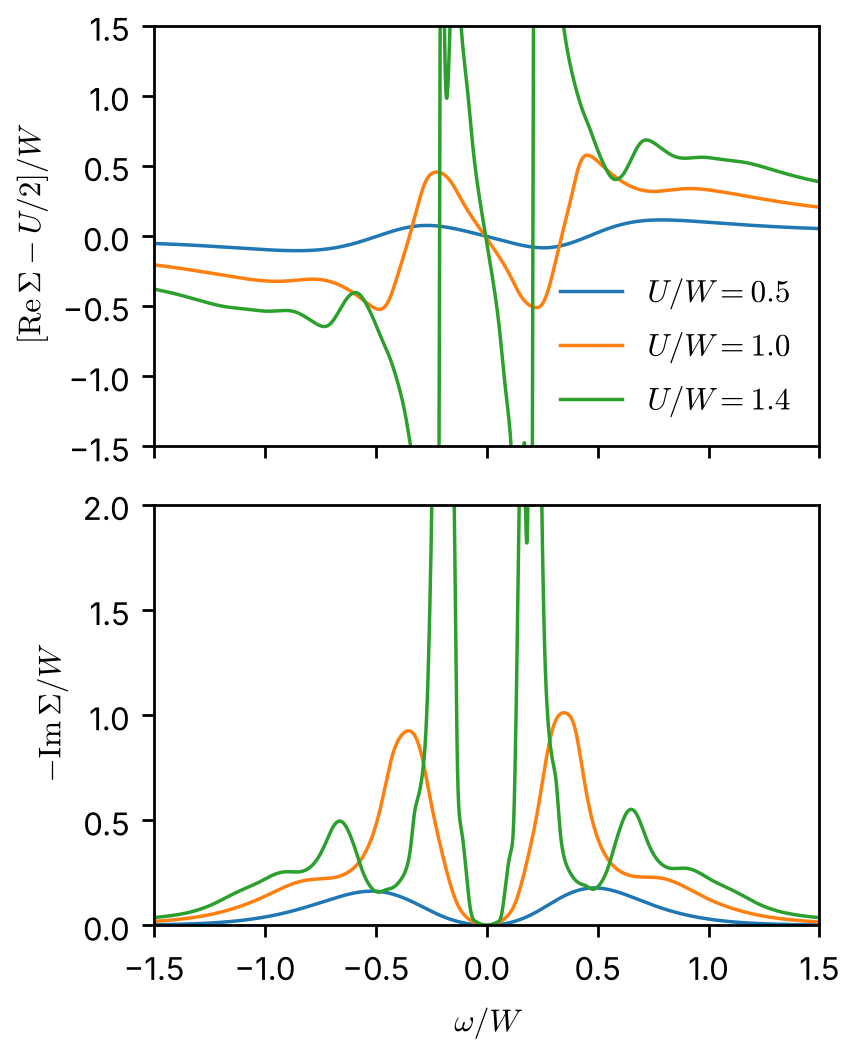}
\caption{Real and imaginary parts of the self-energy (fcc).}
\label{sigma}
\end{figure}

Cuts of the map at fixed $\kk$ show the same evolution in detail
(Fig.~\ref{edc}). A delta function (here slightly broadened) acquires a width,
loses weight to side structures, and splits into three. Behind this stands the
self-energy (Fig.~\ref{sigma}). The steeper the negative slope of
${\rm Re}\,\Sigma$ at $\omega=0$, the smaller is $Z$. The large peaks of
${\rm Im}\,\Sigma$ at finite frequency separate the coherent states from the
incoherent ones.

\subsection{Residue and Fermi surface}

\begin{figure}
\includegraphics[width=\columnwidth]{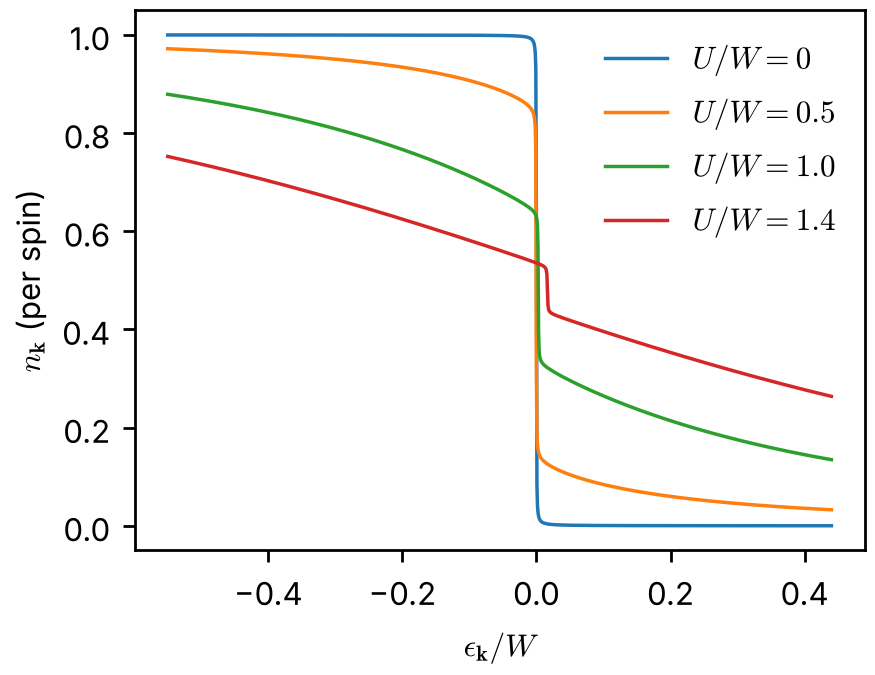}
\caption{Momentum distribution per spin versus band energy (fcc).}
\label{nk}
\end{figure}

Figure~\ref{nk} shows $n_\kk$ at $T=0$ as a function of the band energy
$\epsilon_\kk$. The step shrinks with growing $U$, while its position stays
where it was: a momentum-independent $\Sigma$ does not move the Fermi surface.
The heights of the step, 0.70, 0.30 and 0.09 at $U/W=0.5$, 1 and 1.4, agree
with $Z=0.71$, 0.31 and 0.095 found from the slope of $\Sigma$.
At the same time the Fermi velocity is multiplied by $Z$: in DMFT the
effective mass is $m^*/m=1/Z$ relative to the band mass.

\begin{figure*}
\includegraphics[width=0.85\textwidth]{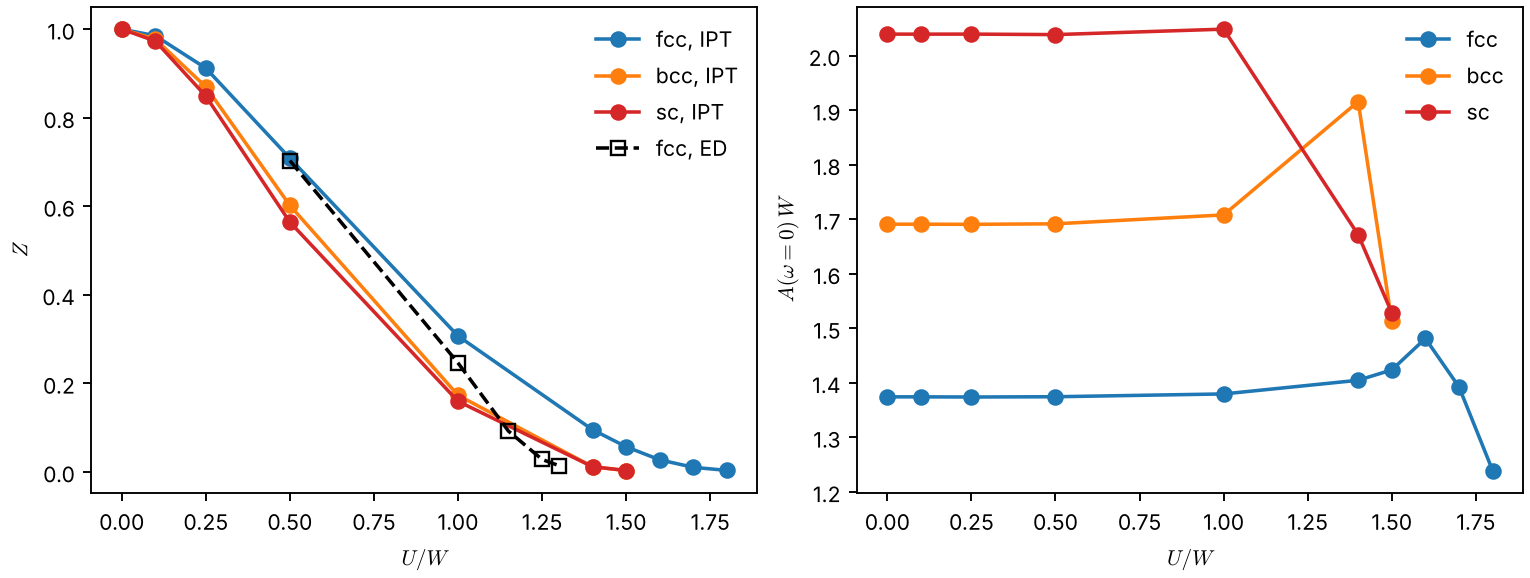}
\caption{Quasiparticle residue (left) and spectral density at the Fermi level
(right) versus $U/W$. ED denotes exact diagonalization.}
\label{Z}
\end{figure*}

The dependence $Z(U)$ for the three lattices is shown in Fig.~\ref{Z}.
The vanishing of $Z$ signals the Mott transition: in IPT at $U_c/W\approx1.8$
for fcc and 1.5--1.6 for bcc and sc. An exact-diagonalization solver gives
about 1.3 for fcc. The lesson is general: the qualitative picture is robust,
but numbers near the transition depend on how the impurity problem is solved.

\subsection{More than one band}

\begin{figure*}
\includegraphics[width=0.99\textwidth]{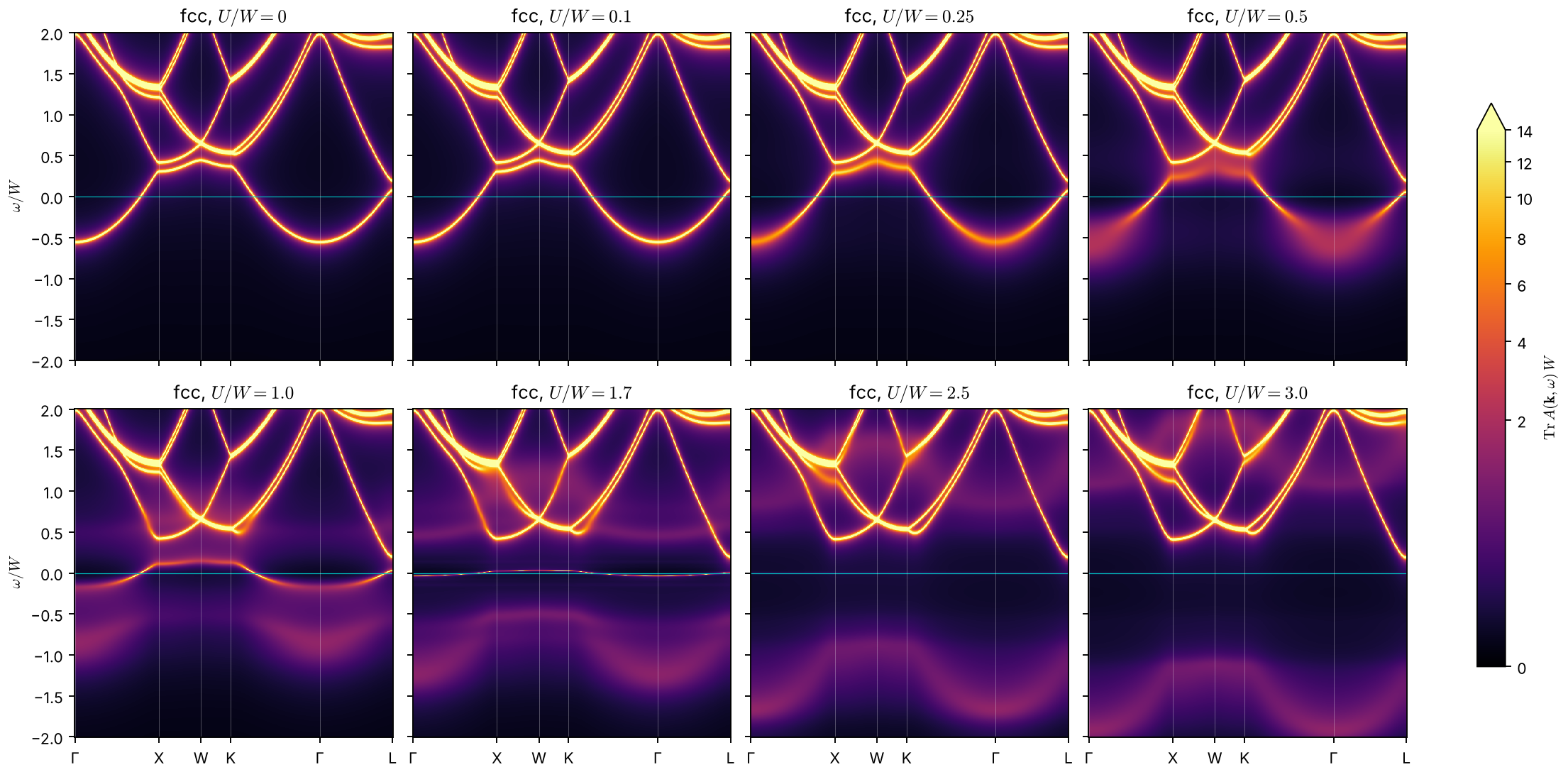}
\caption{Multiband spectral maps (fcc, eight bands, interaction on the $s$
orbital). Higher temperature and broadening are used than in Fig.~\ref{map}.}
\label{multi}
\end{figure*}

Real crystals have many bands. We repeated the calculation with eight bands,
applying $U$ only to the $s$-like orbital centred on each proton
(Fig.~\ref{multi}). The states of mainly $s$ character behave as before.
The higher bands, where the $s$ weight is small, remain sharp and almost unmoved.
In the insulating regime they lie below the upper Hubbard band, so the smallest
gap is between the lower Hubbard band and the second band. The insulator is then
of the charge-transfer rather than the Mott--Hubbard type. Which orbitals are
correlated, and where the others lie, is a central question in the physics of
transition-metal oxides.

\subsection{How correlated would hydrogen be?}

A cRPA  estimate \cite{SadJL} of the on-site interaction with static screening
gives $U/W\approx0.22$ at $r_s=1$. Within this model hydrogen at
such a density is weakly correlated, and band theory is a good starting point.
The large values of $U$ above are a thought experiment. It is nevertheless a
useful one: the same sequence of spectra occurs in materials with narrow
$d$ or $f$ bands, where $U$ is comparable with $W$.

\section{Connection with ARPES}

In a photoemission experiment a photon of energy $h\nu$ ejects an electron
whose kinetic energy and direction are measured. From conservation laws one
reconstructs the binding energy and the momentum parallel to the surface.
In the sudden approximation \cite{Damascelli03,Sobota21}
\begin{equation}
I(\kk,\omega)\propto|M_\kk|^2f(\omega)\,A(\kk,\omega),
\end{equation}
convoluted with the experimental resolution. Here $M_\kk$ is the dipole matrix
element, which depends on photon energy and polarization. ARPES therefore sees
the occupied part of the spectral density. A cut at fixed $\kk$ is called an
energy distribution curve (EDC), a cut at fixed $\omega$ a momentum distribution
curve (MDC). The position of a peak gives $E_\kk$, its width gives $\gamma_\kk$,
and the ratio of the measured velocity to the band velocity estimates the mass
renormalization.

\begin{figure*}
\includegraphics[width=0.99\textwidth]{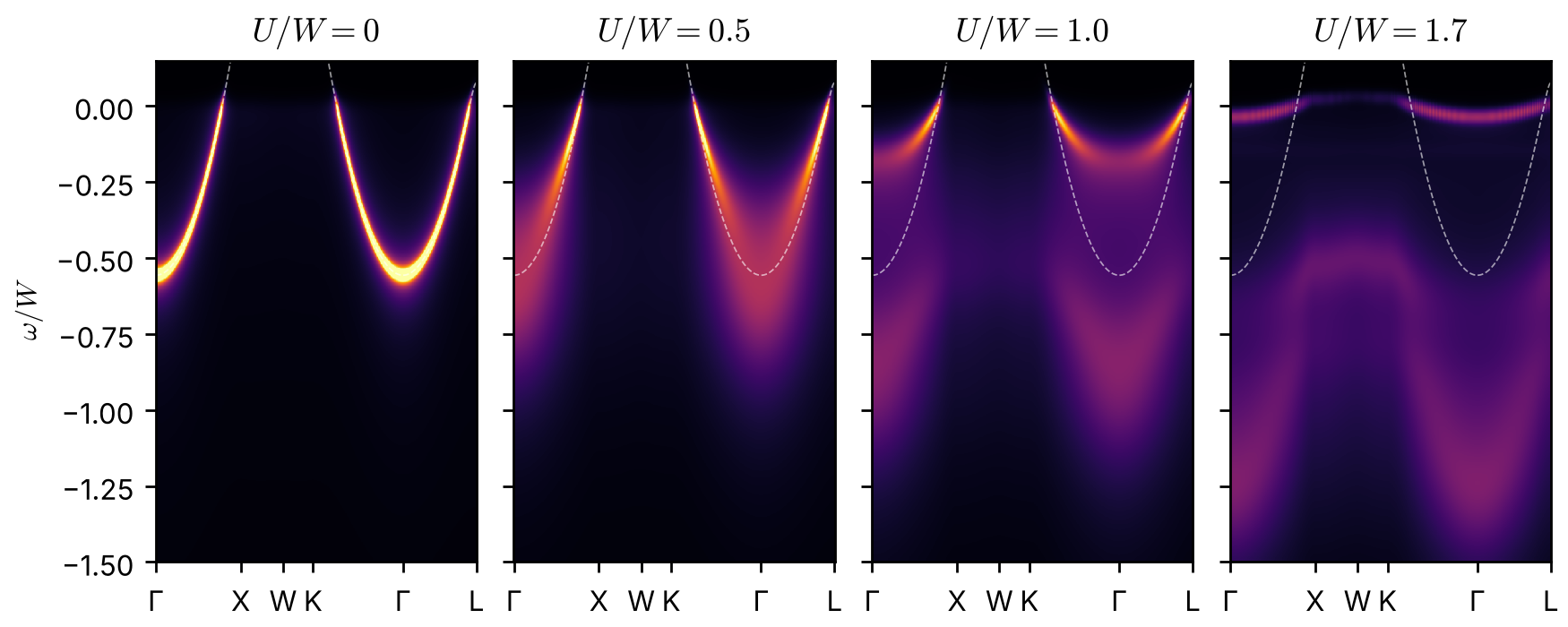}
\caption{Simulated ARPES intensity $f(\omega)A(\kk,\omega)$ (multiband model,
fcc, $T=0.01W$, Gaussian resolution of standard deviation $0.012W$, unit matrix
elements). The dashed line is the band-theory dispersion.}
\label{arpes}
\end{figure*}

Figure~\ref{arpes} shows what an idealized experiment on our model would record.
We set $M_\kk=1$ and neglect background, surface effects and $k_z$ broadening,
all of which matter in practice.

Such features are observed in real correlated materials. In the metallic oxide
SrVO$_3$ photoemission finds a quasiparticle band with roughly doubled effective
mass together with incoherent weight from the lower Hubbard band \cite{Yoshida05}.
In Sr$_2$RuO$_4$ high-resolution ARPES allows a detailed comparison of
quasiparticle velocities with DFT and DMFT \cite{Tamai19}.

\section{A short dictionary and the limits of the picture}
\begin{table*}
\caption{Two languages for electrons in crystals.}\label{dict}
\begin{ruledtabular}
\begin{tabular}{lll}
Question & Band theory / Kohn--Sham & Many-body theory\\ \hline
Basic object & dispersion $\epsilon_n(\kk)$ & spectral density $A(\kk,\omega)$\\
Picture & curves & maps\\
Lifetime & infinite & $\hbar/2\gamma_\kk$\\
Weight of a state & 1 & quasiparticle $Z_\kk$, rest incoherent\\
Effective mass & from band curvature & renormalized; $1/Z$ times band value
in DMFT\\
Step in $n_\kk$ at $k_F$ & 1 & $Z$\\
Half-filled band & metal & metal or Mott insulator\\
Experiment & peak positions & full ARPES intensity\\
\end{tabular}
\end{ruledtabular}
\end{table*}
Table~\ref{dict} summarizes the correspondence.
Band theory is not wrong: it is the limit of the wider description in which
$\Sigma$ can be neglected or absorbed into the potential. Far from this limit
even the question ``what is the energy of the electron with momentum $\kk$?''
may have no single answer.

DMFT has its own limits. It neglects the momentum dependence of $\Sigma$,
and so cannot describe effects of spatial correlations such as the pseudogap
caused by short-range antiferromagnetic or charge fluctuations, or $d$-wave
pairing. Cluster extensions, diagrammatic extensions, and approaches that add
a momentum-dependent self-energy to DMFT \cite{Maier05,Rohringer18,Sad05}
address this; simple models of fluctuating gaps give further insight \cite{KNS}.
We also considered only paramagnetic states, although magnetic order is natural
near half filling. Weakly correlated materials, on the other hand, can show
finite lifetimes and satellites that are well described by perturbative methods
such as the $GW$ approximation \cite{Hedin65}.

\section{Conclusions}
The passage from dispersion curves to spectral maps is a change of language more
than a change of subject. The Bloch band remains the skeleton: Hubbard bands
and quasiparticle bands inherit its shape. Interactions add new quantities
(damping, residue, incoherent weight) that have no place in one-electron theory
and that are directly accessible to modern spectroscopy. A model as simple as
electrons among protons with a local repulsion is enough to see all of them.


\appendix

\section{Supplemental Material}

\subsection{Model Details}

The one-electron problem is (atomic units)
\begin{equation}
\begin{split}
\Big[-\frac{\nabla^2}{2}+\sum_{\bm G\neq0}V_{\bm G}e^{i\bm G\cdot\bm r}
\Big]\psi_{n\bm k}=\epsilon_{n\bm k}\psi_{n\bm k},\\
V_{\bm G}=-\frac{4\pi}{\Omega G^2\varepsilon(G)},
\end{split}
\end{equation}
where $\Omega=4\pi r_s^3/3$ is the cell volume and $\varepsilon(G)$ the static
Lindhard dielectric function. It is solved in plane waves with
$|\bm G|\le 8k_F$. At $r_s=1$ the lowest band is separated from the second one
by a nonzero direct gap at every $\bm k$ (minimum $0.19$, $0.21$, and $0.24$ of
the free-electron Fermi energy for fcc, bcc, and sc), although the two bands
overlap in energy. We keep the lowest band $\epsilon_{\bm k}$ only,
\begin{equation}
H=\sum_{\bm k\sigma}\epsilon_{\bm k}c^\dagger_{\bm k\sigma}c_{\bm k\sigma}
+U\sum_i n_{i\uparrow}n_{i\downarrow},
\end{equation}
with one electron per site. The site index refers to the Wannier states of this
band. The energy unit is the full bandwidth $W$, approximately 89, 110, and
129~eV for fcc, bcc, and sc. Energies are measured from the chemical potential.

For reference, the maps also show the second and third bands.
These bands are treated as uncorrelated: $U$ does not act on them, and they are
kept at their $U=0$ positions relative to the Fermi level. This assumes that
the Hartree shift of the lowest band is already contained in the screened
potential (double counting), and neglects interorbital interactions.
All three lattices have these bands above the Fermi level (the minimum of the
second band is $0.20W$, $0.19W$, and $0.07W$ for fcc, bcc, and sc), so that they
are empty and do not change the DMFT solution within this approximation.

\subsection{Method}

In single-site DMFT the self-energy is local,
\begin{equation}
\begin{split}
G(\bm k,\omega)&=\frac{1}{\omega+\mu-\epsilon_{\bm k}-\Sigma(\omega)},\\
G(\omega)&=\int d\epsilon\,\frac{\rho(\epsilon)}{\omega+\mu-\epsilon-\Sigma(\omega)},
\end{split}
\end{equation}
and $\Sigma$ is found from an impurity problem with the Weiss function
${\cal G}_0^{-1}=\omega+\tilde\mu_0-\Delta(\omega)$, where the hybridization
is $\Delta=\omega+\mu-\Sigma-G^{-1}$. The density of states $\rho(\epsilon)$
is computed by the tetrahedron method on a $48^3$ mesh.

Since $\rho(\epsilon)$ is not particle--hole symmetric, we use the modified
iterated perturbation theory (IPT) \cite{Kajueter96,Potthoff97},
\begin{equation}
\Sigma=Un_\sigma+\frac{A\,\Sigma^{(2)}}{1-B\,\Sigma^{(2)}},\quad
A=\frac{n_\sigma(1-n_\sigma)}{n_{0}(1-n_{0})},
\end{equation}
\begin{equation}
B=\frac{U(1-2n_\sigma)-\mu+\tilde\mu_0}{U^2n_{0}(1-n_{0})},
\end{equation}
where $\Sigma^{(2)}$ is the second-order self-energy built on ${\cal G}_0$.
We fix $\tilde\mu_0$ by $n_0=n_\sigma=1/2$, so that $A=1$, and $\mu$ by the
lattice filling. All calculations are done on the real frequency axis at
temperature $T=0.002W$ with broadening $0.004W$ (increased to $0.012W$ in the
wide-range maps). Iterations stop when
$\int|\Delta A(\omega)|d\omega<6\times10^{-4}$. The quasiparticle weight
$Z=[1-\partial{\rm Re}\,\Sigma/\partial\omega]^{-1}$ is evaluated from a finite
difference over $|\omega|<0.01W$; values $Z\lesssim0.02$ are below this
resolution and are only indicative.

As an independent check, the fcc case was solved by exact diagonalization (ED)
\cite{Caffarel94} with one impurity and seven bath levels, the bath being fitted
on the Matsubara axis with a fictitious inverse temperature $\beta=200/W$.

\subsection{Results}

\subsubsection{Momentum-resolved spectral density}

\begin{figure*}
\includegraphics[width=0.88\textwidth]{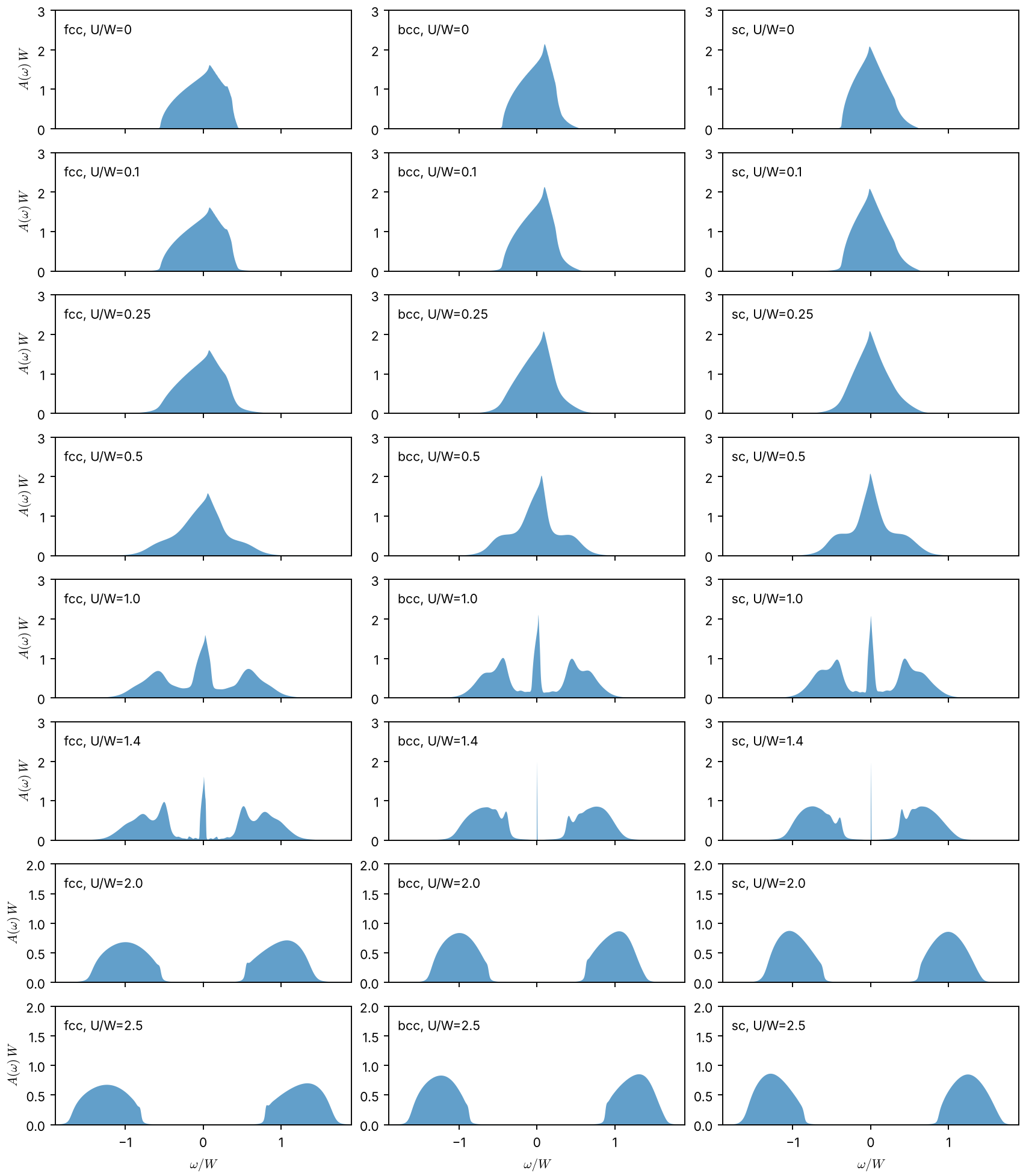}
\caption{Local spectral density $A(\omega)$ for the three lattices.}
\label{fig:dos}
\end{figure*}

\begin{figure*}
\includegraphics[width=0.99\textwidth]{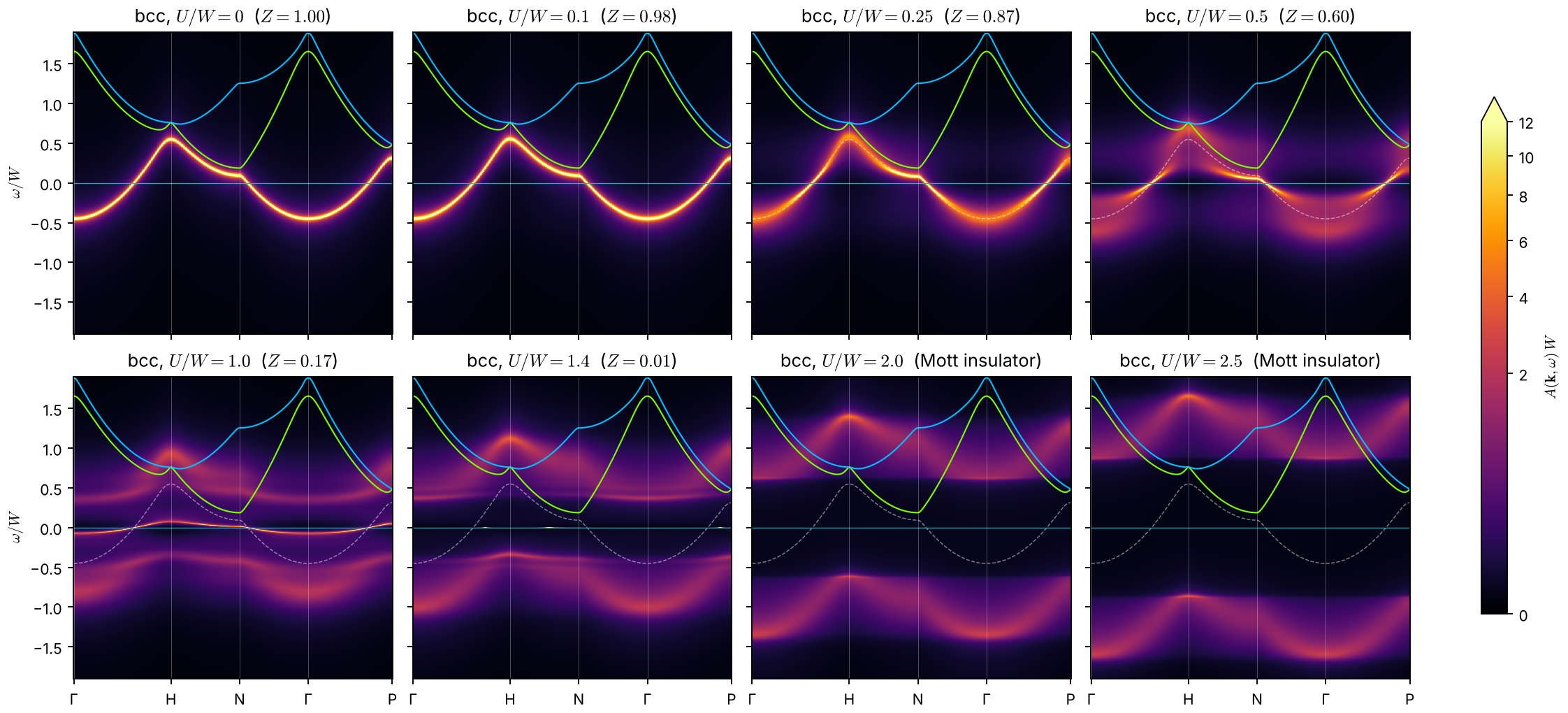}
\caption{The same as in Fig.~\ref{map} for the bcc lattice. At $U/W=1.4$
the quasiparticle band is too narrow to be resolved.}
\label{fig:bcc}
\end{figure*}
\begin{figure*}
\includegraphics[width=0.99\textwidth]{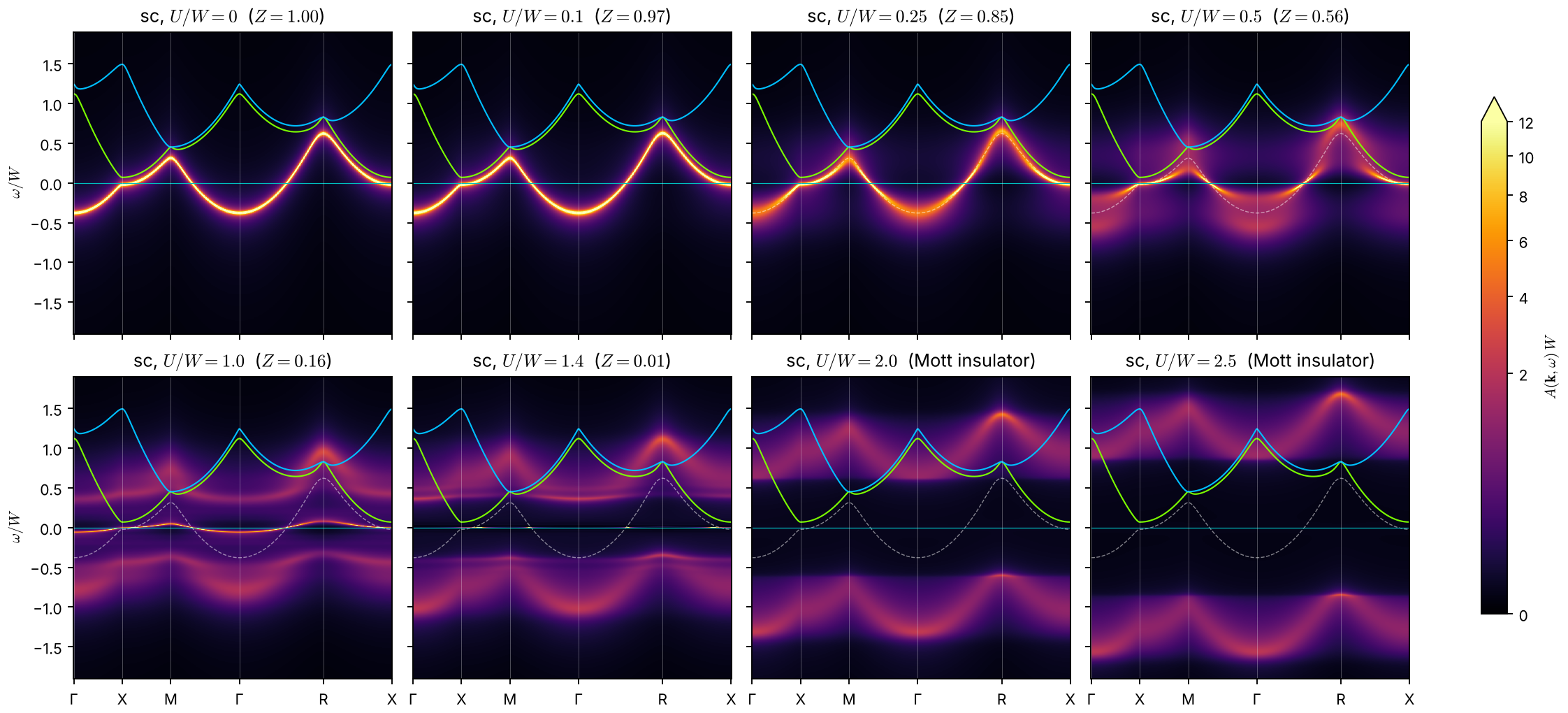}
\caption{The same as in Fig.~\ref{map} for the sc lattice.}
\label{fig:sc}
\end{figure*}
\begin{figure*}
\includegraphics[width=0.92\textwidth]{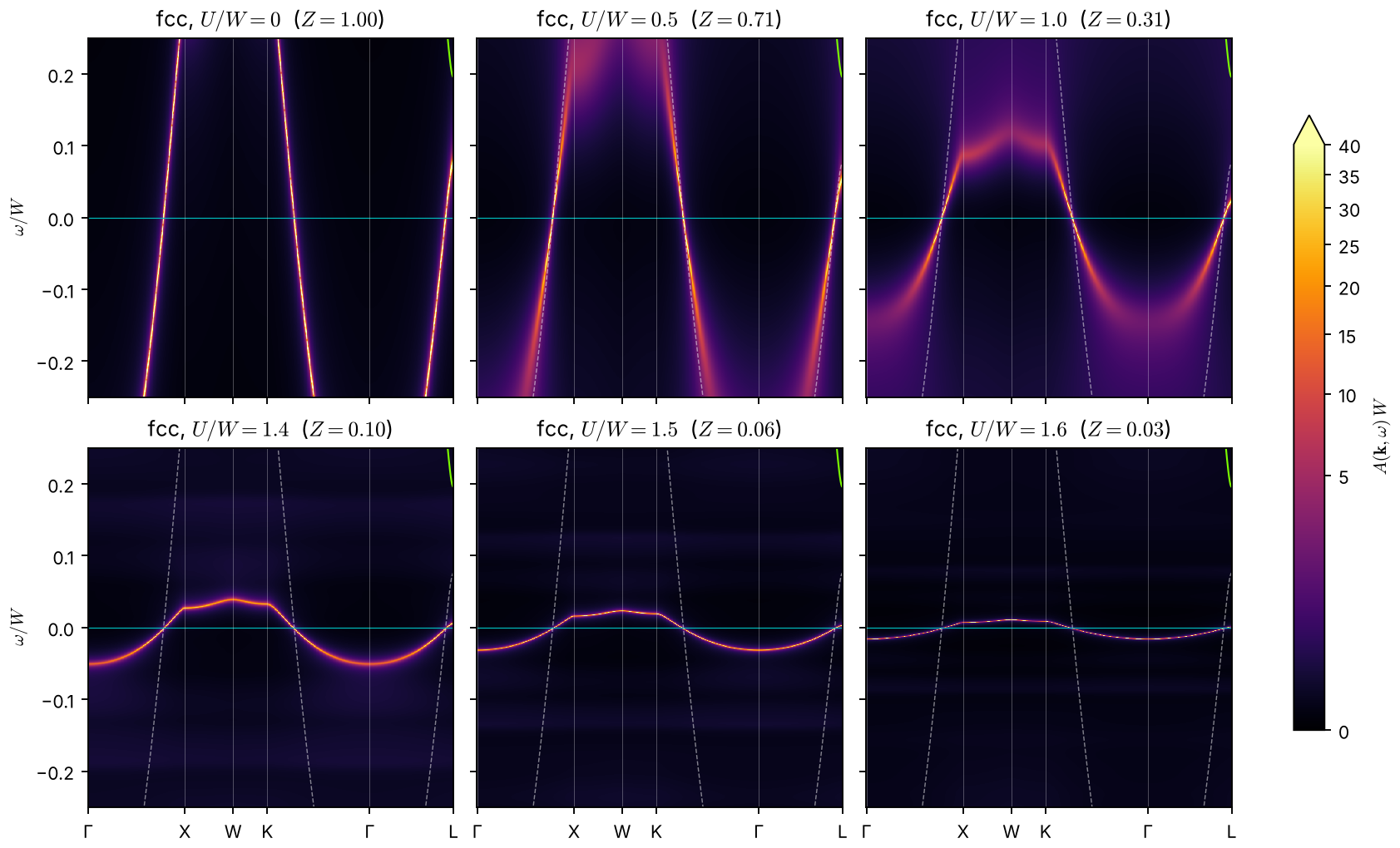}
\caption{Low-energy part of $A(\bm k,\omega)$ for fcc: narrowing of the
quasiparticle band.}
\label{fig:zoom}
\end{figure*}

Figures \ref{fig:bcc}--\ref{fig:sc} show the evolution along the symmetry lines.
At $U=0$ there is a single sharp band close to the free-electron one.
At $U/W=0.1$ the spectrum is practically that of free carriers
($1-Z\approx0.015$ for fcc), and at $U/W=0.25$ a weak damping of the states far
from the Fermi level appears ($Z\approx0.91$). The first of these values is
already above the estimate $U/W\approx0.22$ for atomic hydrogen.
At $U/W=0.5$ the states near the Fermi level remain
sharp, while states far from it are strongly damped. At $U/W=1$ three
structures are well formed: a narrowed quasiparticle band and two broad
Hubbard bands, which keep a dispersion similar to that of the initial band.
Near the transition the quasiparticle band is almost flat (Fig.~\ref{fig:zoom}).
In the insulator only the two dispersive Hubbard bands remain.

\subsubsection{Density of states and self-energy}

The local spectral density (Fig.~\ref{fig:dos}) passes from the asymmetric
band density of states to the three-peak form and then to two bands separated
by a gap. The gap, defined by $A(\omega)W<0.05$, is about $1.0W$ (fcc) and
$1.2W$ (bcc, sc) at $U/W=2$, and $1.5W$ and $1.7W$ at $U/W=2.5$.
This is the gap between the Hubbard bands of the one-band model; the role of
the higher bands is considered in Sec.~\ref{sec:multi}. Since $\Sigma$ does not
depend on $\bm k$, in the metal at $T=0$ the Luttinger theorem
\cite{Luttinger60,MH89} requires the Fermi surface to coincide with that at
$U=0$, while the Fermi velocity is reduced by the factor $Z$. Numerically, the
shift $\mu-{\rm Re}\,\Sigma(0)$ from its $U=0$ value is below $0.03W$ for fcc
up to $U/W=1.5$; it grows closer to the transition (and reaches $0.1W$ for sc
at $U/W=1.4$), where the coherence scale $\sim ZW$ becomes comparable with
temperature and broadening. The self-energy is shown in Fig.~\ref{sigma}:
the slope of ${\rm Re}\,\Sigma$ at $\omega=0$ steepens with $U$, and the peaks
of ${\rm Im}\,\Sigma$ that separate the quasiparticle and Hubbard bands grow and
move towards the Fermi level.

\subsubsection{Mott transition and the role of the lattice}

\begin{table}[b]
\caption{Quasiparticle weight $Z$, IPT (ED is given for fcc), the rms width
$\sigma$ of the initial density of states, and the IPT critical interaction.}
\label{tab:Z}
\begin{ruledtabular}
\begin{tabular}{lcccc}
$U/W$ & fcc & fcc (ED) & bcc & sc\\ \hline
0.1 & 0.985 & -- & 0.977 & 0.973\\
0.25 & 0.91 & -- & 0.87 & 0.85\\
0.5 & 0.71 & 0.70 & 0.60 & 0.56\\
1.0 & 0.31 & 0.25 & 0.17 & 0.16\\
1.4 & 0.095 & $<0.01$ & 0.012 & 0.012\\ \hline
$\sigma/W$ & 0.237 & & 0.194 & 0.195\\
$U_c/W$ & 1.80--1.85 & $\approx1.3$ & 1.5--1.6 & 1.5--1.6\\
\end{tabular}
\end{ruledtabular}
\end{table}
$Z$ decreases monotonically with $U$ (Table~\ref{tab:Z}, Fig.~\ref{Z}).
The bcc and sc lattices localize at smaller $U/W$ than fcc. Their densities of
states are narrower relative to the full bandwidth, and in units of $\sigma$
the IPT estimates are close, $U_c/\sigma\approx7.7$--$8$. In an exactly local
Fermi liquid $A(0)$ stays at its $U=0$ value; the deviations in Fig.~\ref{Z}
near $U_c$ are due to finite temperature and broadening. At the points computed
by both increasing and decreasing $U$ we found no hysteresis; the coexistence
region, expected in DMFT at low temperature \cite{Georges96}, was not mapped.

ED agrees well with IPT at $U/W=0.5$ and reasonably at $U/W=1$, but $Z$ drops
to about $0.01$ already at $U/W\approx1.3$. With a finite bath and finite
fictitious temperature this value is approximate. Thus the qualitative evolution
is the same, while the position of the transition depends noticeably on the
impurity solver.

\subsection{Multiband calculation}\label{sec:multi}

To remove the one-band restriction we keep the eight lowest bands and apply
$U$ to an $s$-like orbital on each site. It is constructed by projecting a
hydrogen $1s$ trial function onto these bands and orthonormalizing,
$P_{n\bm k}\propto\langle\psi_{n\bm k}|g_{1s}\rangle$, $\sum_n|P_{n\bm k}|^2=1$.
The self-energy matrix in the band basis is $P^*_{n\bm k}S(\omega)P_{n'\bm k}$
with $S=\Sigma_{\rm imp}-Un_\sigma$, so that the Hartree term is taken to be
contained in the screened potential. Then
\begin{equation}
{\rm Tr}\,G_{\bm k}=\sum_n\frac{1}{z-\epsilon_{n\bm k}}
+\frac{S\,h_{\bm k}}{1-S g_{\bm k}},\qquad z=\omega+\mu+i\eta,
\end{equation}
with $g_{\bm k}=\sum_n|P_{n\bm k}|^2/(z-\epsilon_{n\bm k})$ and
$h_{\bm k}=\sum_n|P_{n\bm k}|^2/(z-\epsilon_{n\bm k})^2$. The chemical potential
is fixed by one electron per site in all eight bands, and the orbital filling
$2n_\sigma$ is found self-consistently. Here a $40^3$ mesh, $T=0.005W$, and
$\eta=0.015W$ are used ($0.012W$ in the maps). Interactions on $p$-like and
other orbitals are not included.

\begin{figure*}
\includegraphics[width=0.99\textwidth]{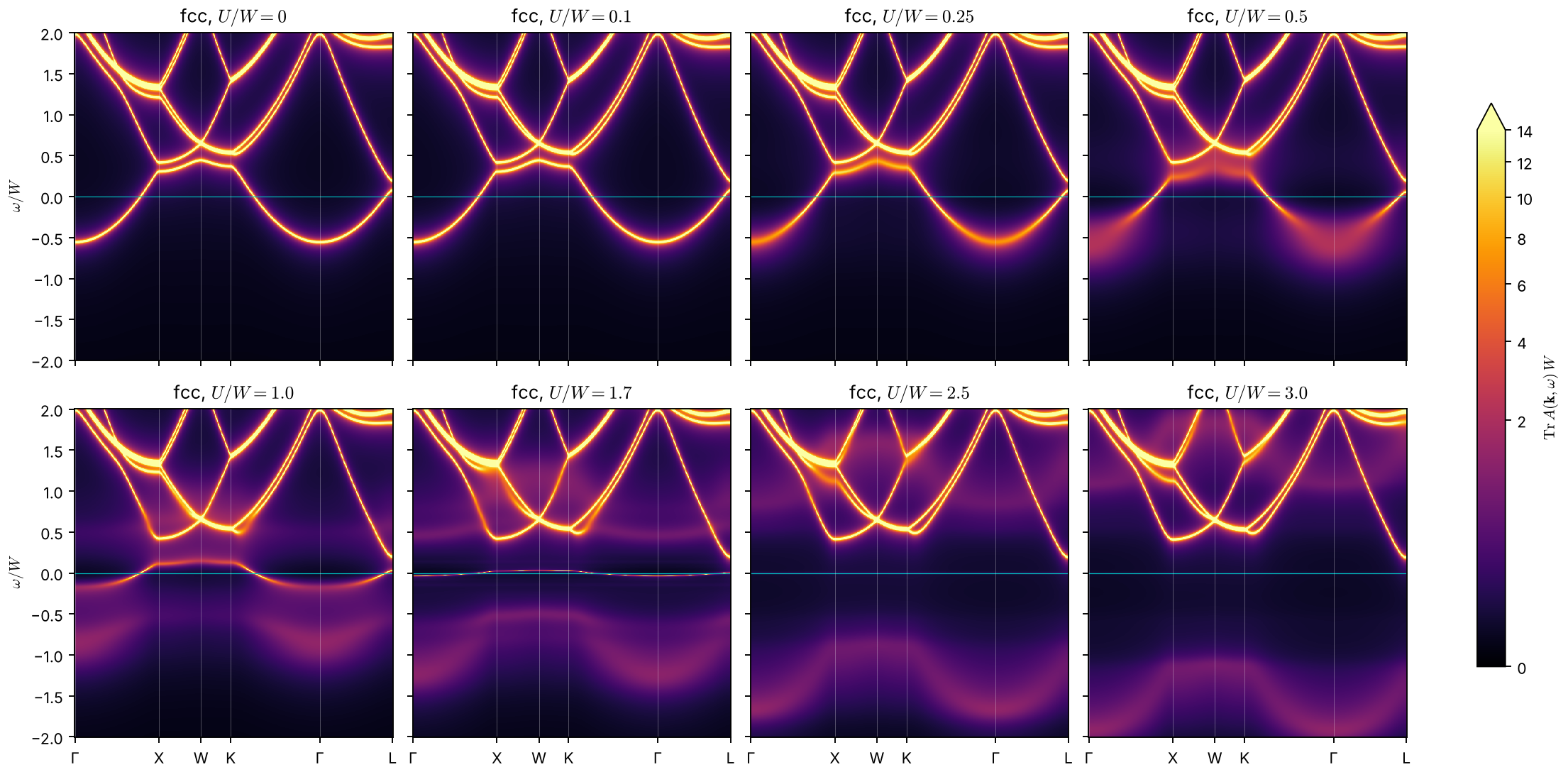}
\caption{Multiband spectral density ${\rm Tr}\,A(\bm k,\omega)$, fcc.}
\label{fig:mbf}
\end{figure*}

\begin{figure*}
\includegraphics[width=0.99\textwidth]{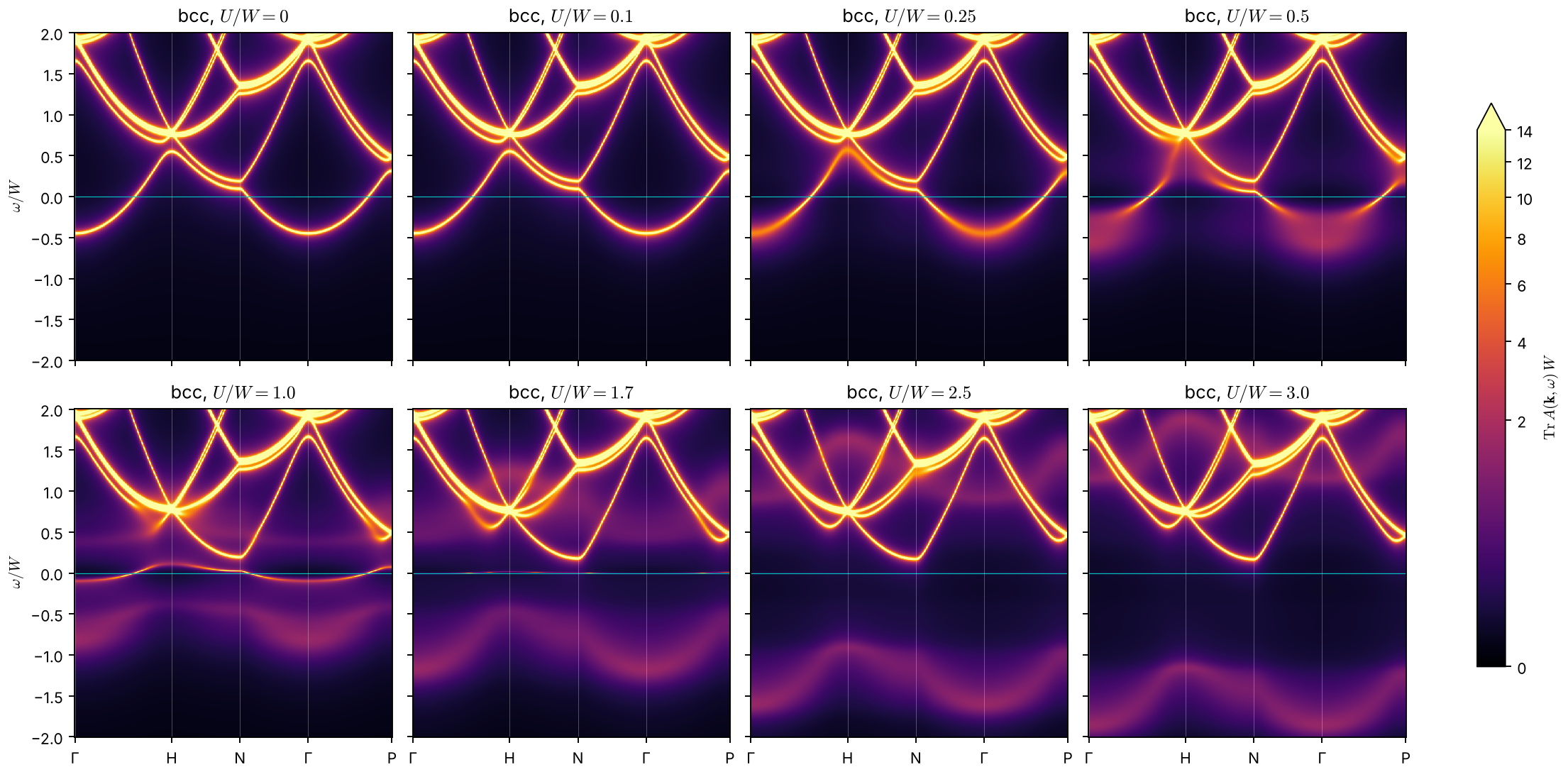}
\caption{The same for bcc.}\label{fig:mbb}
\end{figure*}

\begin{figure*}
\includegraphics[width=0.99\textwidth]{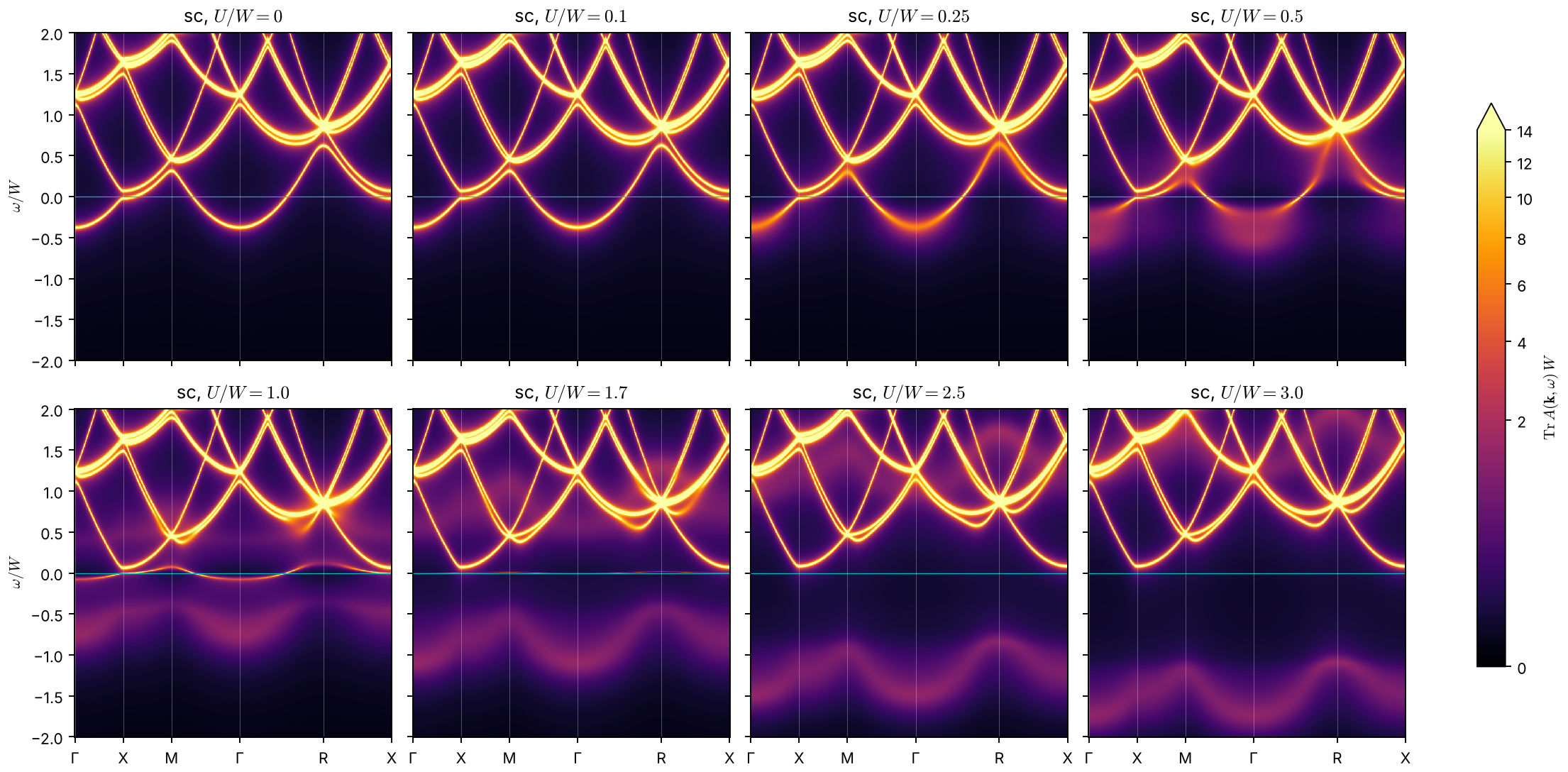}
\caption{The same for sc.}\label{fig:mbs}
\end{figure*}

The $s$-orbital filling stays between 0.985 and 1, i.e.\ close to half filling,
and the Mott physics survives (Figs.~\ref{fig:mbf}--\ref{fig:mbs}).
The higher bands keep their positions relative to the Fermi level almost
unchanged and are only weakly broadened, while the states of predominantly $s$
character split into Hubbard bands. At large $U$ the upper Hubbard band lies
above the bottom of the second band, so that the lowest charge excitation is
from the lower Hubbard band into the higher bands; for fcc at $U/W=3$ this gap
is about $1.1W$. The insulator is thus of the charge-transfer type rather than
a Mott--Hubbard one.

\begin{table}[b]
\caption{$Z$ of the correlated orbital: multiband (8 bands) and one-band
calculations at the same resolution ($T=0.005W$, $\eta=0.015W$).}
\label{tab:mb}
\begin{ruledtabular}
\begin{tabular}{lcccccc}
 & \multicolumn{2}{c}{fcc} & \multicolumn{2}{c}{bcc} & \multicolumn{2}{c}{sc}\\
$U/W$ & 8 & 1 & 8 & 1 & 8 & 1\\ \hline
0.1 & 0.99 & 0.985 & 0.98 & 0.98 & 0.98 & 0.97\\
0.25 & 0.93 & 0.91 & 0.90 & 0.87 & 0.88 & 0.85\\
1.0 & 0.38 & 0.33 & 0.25 & 0.21 & 0.23 & 0.20\\
1.4 & 0.17 & 0.13 & 0.07 & 0.05 & 0.07 & 0.05\\
1.7 & 0.07 & 0.04 & 0.02 & 0.01 & 0.02 & --\\
\end{tabular}
\end{ruledtabular}
\end{table}
Hybridization with the higher bands weakens the correlations somewhat
(Table~\ref{tab:mb}). At this resolution the transition is a smooth crossover,
centred near $U/W\approx2.25$ for fcc and $1.85$ for bcc and sc; these values
should not be compared directly with those of Table~\ref{tab:Z}, obtained at
lower temperature and broadening. Results for fcc with 4, 8, and 12 bands agree
to within $0.003$ in $Z$ at $U/W=1$ and $2$, and replacing the subtracted term
by the fully-localized-limit form $U(2n_\sigma-1/2)$ changes $Z$ by less
than $0.001$.


\begin{figure*}
\includegraphics[width=0.99\textwidth]{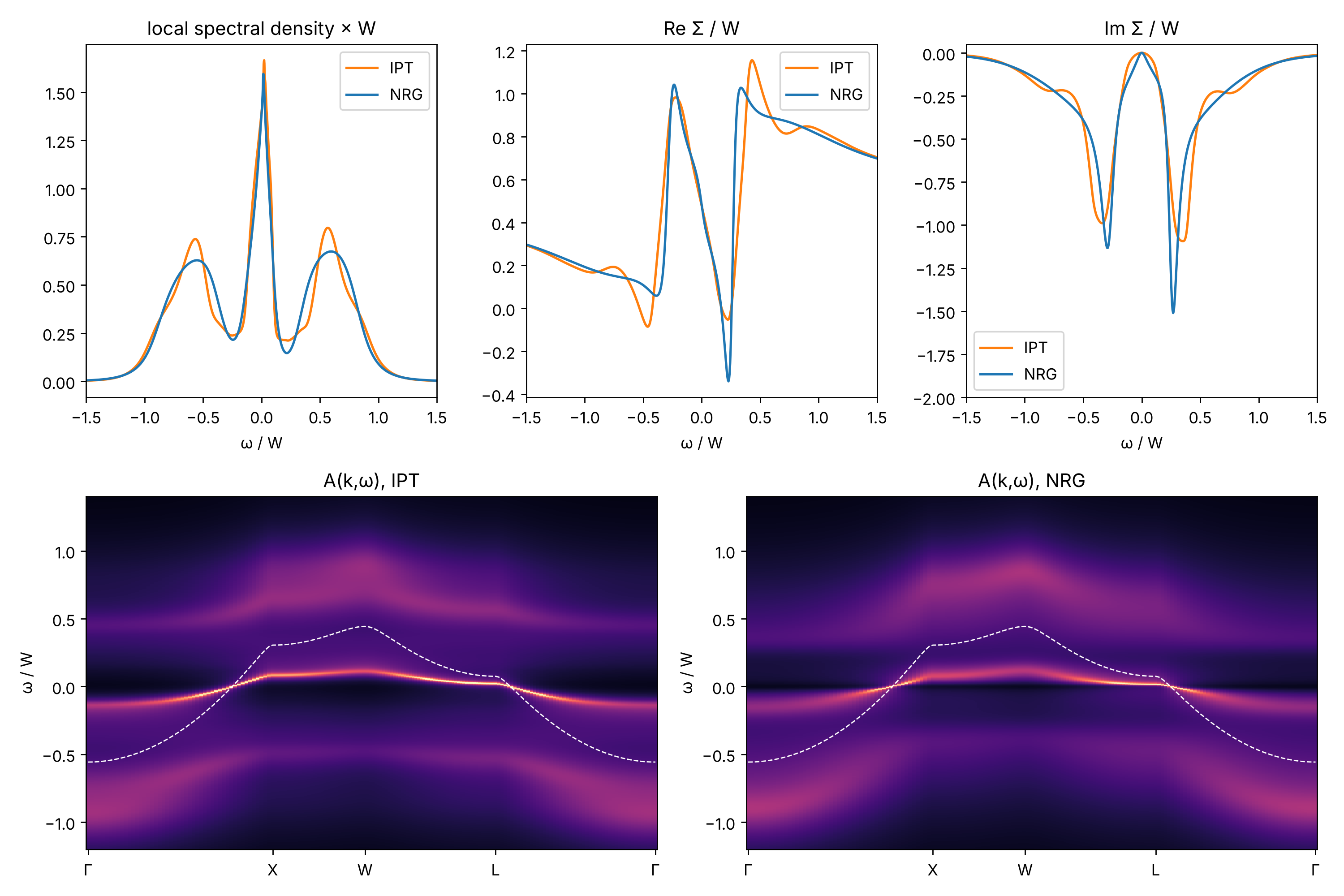}
\caption{Comparison of the IPT and NRG impurity solvers within DMFT (fcc, one
band, $U/W=1$). Top: local spectral density and real and imaginary parts of
the self-energy. Bottom: spectral maps $A(\kk,\omega)$; the dashed line is the
band-theory dispersion. A small additional broadening, $0.008W$, is used in the
maps.}
\label{iptnrg}
\end{figure*}

\subsection{Constrained RPA estimate of the on-site interaction}\label{app:crpa}

To estimate the value of $U$ appropriate to the model we use the constrained
random-phase approximation (cRPA) \cite{Aryasetiawan04}. The bare Coulomb
interaction $v(\bm q+\bm G)=4\pi/|\bm q+\bm G|^2$ is screened by all static
particle--hole transitions except those within the correlated (lowest) band,
which are treated by the Hubbard model itself. Since the higher bands are empty,
the remaining polarization is (atomic units)
\begin{align}
P^{r}_{\bm G\bm G'}(\bm q)&=\frac{4}{N_k\Omega}
\sum_{\bm k}\sum_{m\ge2}f_{1\bm k}\nonumber\\
&\quad\times\frac{M_{m\bm k}(\bm q+\bm G)\,M^{*}_{m\bm k}(\bm q+\bm G')}
{\epsilon_{1\bm k}-\epsilon_{m,\bm k+\bm q}},\nonumber\\
M_{m\bm k}(\bm q+\bm G)&=\langle\psi_{m,\bm k+\bm q}
|e^{i(\bm q+\bm G)\cdot\bm r}|\psi_{1\bm k}\rangle,
\end{align}
where $f_{1\bm k}$ is the occupation per spin and $\Omega$ the cell volume.
The factor 4 accounts for spin and for the two time orderings, which are equal
by symmetry. The partially screened interaction, including local fields, is
\begin{equation}
W^{r}=v^{1/2}\left[1-v^{1/2}P^{r}v^{1/2}\right]^{-1}v^{1/2}.
\end{equation}
The Wannier orbital $w$ is constructed from the Bloch states $\psi_{1\bm k}$,
with phases chosen so that their projections on a hydrogen $1s$ trial function
are positive. With
\begin{equation}
\rho(\bm q+\bm G)=\frac1{N_k}\sum_{\bm k}\langle\psi_{1,\bm k+\bm q}
|e^{i(\bm q+\bm G)\cdot\bm r}|\psi_{1\bm k}\rangle
\end{equation}
the on-site interaction is
\begin{equation}
U=\frac1{N_q\Omega}\sum_{\bm q}\sum_{\bm G\bm G'}\rho^{*}(\bm q+\bm G)\,
W^{r}_{\bm G\bm G'}(\bm q)\,\rho(\bm q+\bm G').
\end{equation}
The nearest-neighbor interaction $V$ is given by the same expression with the
additional factor $\cos(\bm q\cdot\bm R)$, averaged over the nearest-neighbor
vectors $\bm R$.

We use $8^3$ meshes of $\bm k$ and $\bm q$ points, 16 bands, plane waves up
to $7k_F$, and a response cutoff $|\bm q+\bm G|\le3.5k_F$. The integrable
singularity at $\bm q=0$ is integrated over a sphere of the volume of one mesh
cell, with the head of the inverse dielectric matrix taken from the neighboring
$\bm q$ points. For fcc, increasing the number of bands to 30 or the response
cutoff to $4.5k_F$ changes $U$ by less than 0.01~eV, while a $10^3$ mesh gives
19.9 instead of 19.6~eV. Mesh convergence was not tested for bcc and sc.

\begin{table}[h]
\caption{Interaction parameters at $r_s=1$ (energies in eV). ``Full RPA''
includes also the transitions within the lowest band and is shown for
comparison only.}
\label{tab:crpa}
\begin{ruledtabular}
\begin{tabular}{lccc}
 & fcc & bcc & sc\\ \hline
Bare $U$ & 25.9 & 26.1 & 27.4\\
cRPA $U$ & 19.6 & 19.8 & 18.6\\
Full RPA $U$ & 7.5 & 7.2 & 8.5\\
cRPA $V$ & 9.4 & 9.7 & 8.7\\
$W$ & 89 & 110 & 129\\
$U/W$ & 0.22 & 0.18 & 0.14\\
$(U-V)/W$ & 0.11 & 0.09 & 0.08\\
\end{tabular}
\end{ruledtabular}
\end{table}

The results are collected in Table~\ref{tab:crpa}. Screening by the higher
bands is weak: for fcc it reduces $U$ by about one quarter. The intersite
interaction is not small, $V\approx U/2$. Taking $U-V$ as a rough effective
on-site interaction would reduce the estimate further. In either case
$U/W\lesssim0.25$, where the DMFT calculations give a quasiparticle residue
$Z\gtrsim0.9$: the model at this density is weakly correlated. The estimate is
static and is not self-consistent. If $U$ is applied instead to the $s$-like
orbital of the eight-band model, with the transitions within this orbital
excluded by projector weights, we obtain similar values, $U\approx19.5$--$21$~eV.

\subsection{How much depends on the impurity solver: IPT versus NRG}
\label{app:solvers}

The only step of the DMFT cycle that requires a genuine many-body approximation
is the solution of the impurity problem. In the main text we use IPT. To see
what can be trusted, we repeat one representative calculation (fcc lattice,
one band, $U/W=1$) with the numerical renormalization group (NRG)
\cite{Wilson75,Bulla08}.

In NRG the continuum of bath states is discretized on a logarithmic energy
mesh, mapped onto a semi-infinite chain, and diagonalized iteratively, keeping
only the low-energy states. The method is nonperturbative in $U$ and works
directly at real frequencies, with its best resolution near the Fermi level.
At high energies the resolution is limited, because the discrete spectrum has
to be artificially broadened. We use the NRG Ljubljana code \cite{ZitkoCode}
with the discretization parameter $\Lambda=2$, averaging over four shifted
meshes \cite{Zitko09}, the full-density-matrix algorithm \cite{Weichselbaum07},
and $T=10^{-5}W$. The self-energy is obtained from correlation functions of the
impurity \cite{Bulla98,Kugler22} rather than from the Dyson equation. The IPT
results shown here are computed at $T=0$ with an independent implementation,
using the same band density of states.

\begin{table}
\caption{IPT and NRG results for $U/W=1$ (fcc). Energies are in units of $W$,
spectral densities in units of $1/W$. The bare density of states at the Fermi
level is 1.39.}
\label{tab:iptnrg}
\begin{ruledtabular}
\begin{tabular}{lcc}
Quantity & IPT & NRG\\ \hline
Residue $Z$ & 0.29 & 0.21\\
Effective mass $m^*/m=1/Z$ & 3.4 & 4.7\\
$A_{\rm loc}(0)$ & 1.40 & 1.39\\
Maxima of Hubbard bands & $-0.57$, $0.57$ & $-0.55$, $0.59$\\
Peaks of $|{\rm Im}\,\Sigma|$ & $-0.34$, $0.35$ & $-0.29$, $0.27$\\
\end{tabular}
\end{ruledtabular}
\end{table}

The results are shown in Fig.~\ref{iptnrg} and Table~\ref{tab:iptnrg}. The two
solvers give the same qualitative picture: a narrow quasiparticle band at the
Fermi level and two broad Hubbard bands which follow the shape of the original
dispersion. The value $A_{\rm loc}(0)$ agrees in both cases with the bare
density of states, as it should for a momentum-independent self-energy in a
Fermi liquid at $T=0$. The positions of the Hubbard bands are also close.

The quantitative difference is in the low-energy scale. NRG gives a smaller
residue, $Z\approx0.21$ instead of 0.29 (the value quoted in the main text,
obtained with a different implementation of IPT, is 0.31). Accordingly, the
quasiparticle band is narrower, the effective mass is about 40\% larger, and
the peaks of ${\rm Im}\,\Sigma$, which separate the quasiparticle band from the
Hubbard bands, lie closer to the Fermi level. This indicates that IPT
underestimates the strength of correlations at this value of $U$, and one may
expect that it also overestimates the critical value $U_c$ of the Mott
transition; this expectation has to be checked by NRG calculations at larger
$U$.

The finer details of the Hubbard bands should not be compared too literally.
The shoulders visible in the IPT curves are absent in NRG, but this may be a
consequence of the NRG broadening as well as of the approximations of IPT. A
further independent test could be provided by continuous-time quantum Monte
Carlo \cite{Gull11}, which is statistically exact but works on the imaginary
time axis. Our conclusion is that IPT is adequate for the qualitative evolution
of the spectra discussed in this article, while numerical values of $Z$ and
$U_c$ should be regarded as approximate.


\end{document}